# Tip-enhanced vibrational and electronic coupling in a twisted $ReS_2/ReSe_2$ heterostructure

Sean Knapp[1], Yasinthara M. Wadumesthri[1], Ravinder Sharma[2,3], Roshan Padhan[4], Nihar R. Pradhan[4], Humberto Rodriguez Gutierrez[1], Denis Karaiskaj[1] and Dmitri V. Voronine[2,*]

*[1]Department of Physics, University of South Florida, Tampa, FL, 33620, USA*

*[2]NanoScience Technology Center, University of Central Florida, Orlando, FL, 32826, USA*

*[3]Department of Physics, University of Central Florida, Orlando, Florida, USA, 32816*

*[4]Layered Materials and Device Physics Laboratory, Department of Chemistry, Physics and Atmospheric Science, Jackson State University, Jackson, MS 39217, USA*

*[*]Corresponding author: dmitri.voronine@gmail.com*

## Abstract

Anisotropic rhenium dichalcogenides $ReSe_2$ and $ReS_2$ are promising direct bandgap material, offer promising polarization-sensitive optoelectronic applications; however, their weak photoluminescence (PL) poses a challenge for their optical readout capabilities. Here, we investigate a $ReS_2/ReSe_2$ vertical heterostructure (HS) with a $60°$ twisting angle using polarization-resolved far-field spectroscopy and Au-tip-enhanced PL (TEPL) and Raman scattering (TERS) at room temperature. The heterostructure exhibits an additional polarization dependent PL feature at 1.36 eV, originated from the coupling-related hybrid excitonic transition. Distance-dependent TEPL spectra reveals an enhanced contact-induced $ReS_2$ $X_2$ exciton (1.51 eV) response in the heterostructure. The TEPL mapping reveals the additional nanoscale heterogeneous $X_2$ response. The TERS response exhibits vibrational mode dependent, in contact, high frequency modes 308 and 410 $cm^{-1}$ showing stronger enhancement in the HS than in isolated $ReS_2$. These observations suggests tip contact-dependent changes in electromagnetic coupling, local deformation and interfacial electronic interactions, potentially hot-carrier injection and quantum tunneling. The correlated AFM, TEPL and TERS measurements reveal nanoscale electronic and vibrational coupling in the twisted $ReS_2/ReSe_2$ heterostructure, providing interfacial coupling mechanism for polarization sensitive optoelectronic devices.

# 1. Introduction

Two-dimensional rhenium dichalcogenides exhibit pronounced in-plane anisotropy arising from their low-symmetry crystal structure, enabling polarization-dependent optical and electronic responses. $ReS_2$ crystals exhibit linearly polarized exciton states $X_1$ – $X_3$ that have distinct polarized properties [1]. $ReS_2/ReSe_2$ heterojunctions have been investigated for infrared detection and carrier separation [2]. Unlike conventional group-VI transition-metal dichalcogenides, $ReS_2$ retains substantial monolayer-like optical character in thick flakes [3], although stacking-dependent excitonic properties demonstrate that interlayer coupling is not negligible [4]. Recent work on twisted $ReS_2/ReSe_2$ heterobilayers has established twist-dependent polarized interlayer exciton emission near 1.2 eV [5]. Controlling the excitonic response and optical signal yield in multilayer anisotropic heterostructures is therefore of interest for nanoscale optoelectronic applications.

Strain engineering provides a way to modify semiconductor band edges, exciton energies and carrier transport. Local strain applied with a scanning probe has been used to manipulate monolayer $WSe_2$ excitonic emission [6], while strain-dependent Raman measurements establish that the phonons of $ReS_2$ are mechanically tunable [7]. Hydrostatic-pressure experiments on $ReS_2$ indicate relatively weak interlayer interactions [3]; however, a localized tip load differs from homogeneous hydrostatic pressure and may modify interfacial spacing, local strain and electronic coupling. Here we investigate whether an externally applied nanoscale tip load modifies the optical response of a twisted multilayer $ReS_2/ReSe_2$ interface relative to adjacent isolated $ReS_2$.

Plasmonic nanostructures can enhance PL [8,9] and Raman scattering [10,11] through local electromagnetic fields and, where electronic coupling is appreciable, through changes in the electronic response of the sample. In tip-enhanced spectroscopy, the near-field localization at the apex provides access to sub-diffraction optical heterogeneity. TEPL and TERS have been used to investigate excitonic and vibrational responses in transition-metal dichalcogenides [6,9,12–19] and their heterostructures [20–25]. In an anisotropic material, the tip field also couples selectively to excitonic transition dipoles and components of the Raman tensor. The strength and spectral character of the localized plasmonic field depend on tip–sample distance (TSD) and the dielectric environment [26]. In conductive nanogaps, sufficiently small separation can enable quantum tunneling, modifying the plasmon response and limiting the classical field enhancement [27–32].

Contact can simultaneously alter strain, optical coupling and charge transfer. In related tip-enhanced experiments, contact-dependent Raman changes have been associated with a transition from electromagnetic to chemical enhancement [33].

Here, we exploit controlled approach and contact in the classical plasmonic (before contact) and quantum tunneling plasmonic (after contact) regimes to compare the optical responses of $ReS_2$ and the $ReS_2/ReSe_2$ coupling, attributing the measured intensity contrast to various enhancement mechanisms. We combine polarization-resolved far-field PL and Raman spectroscopy with distance-dependent TEPL/TERS and correlated AFM imaging of a twisted $ReS_2/ReSe_2$ heterostructure on $SiO_2/Si$. By comparing band- and mode-specific signal changes within each material and between the HS and isolated $ReS_2$, we evaluate complementary contact-dependent PL and Raman contrasts at the interface.

# 2. Materials and Methods

## 2.1. Sample preparation

### Mechanical Exfoliation of $ReS_2$ and $ReSe_2$

Bulk single crystals of $ReS_2$ and $ReSe_2$ were grown via the chemical vapor transport (CVT0 technique. A small crystal fragment (~1 mm) was taken and mechanically exfoliated using blue Nitto adhesive tape. The exfoliated flakes were then transferred onto $SiO_2/Si$ substrates (285 nm $SiO_2$), which were sequentially cleaned using acetone and isopropyl alcohol (IPA), followed by oxygen plasma treatment to remove organic residues and improve surface adhesion. This method enables the isolation of as-grown-quality atomically thin layered flakes of 2D materials. Suitable $ReS_2$ and $ReSe_2$ flakes were first identified under an optical microscope based on their optical contrast and lateral dimensions for subsequent transfer.

### Dry Transfer and Stacking of $ReS_2/ReSe_2$ Heterostructure

The few layered $ReS_2/ReSe_2$ heterostructure was fabricated using a deterministic dry transfer technique with a micromanipulator-assisted transfer stage (HQ Graphene Inc.). A transfer-stamp was prepared on a transparent glass slide using a layered stack of glass/PDMS/2D_cl-PC (2D-cl-PC is a polycarbonate polymer obtained from HQ Graphene Inc.). The stamp was first aligned above the selected $ReS_2$ flake (intended for pickup) and brought into gentle contact under controlled positioning. The stage temperature was increased to ~110 °C and maintained for 2 min to enhance adhesion between the polymer layer and the flake, followed by cooling to ~80 °C. Upon retracting the stamp, the $ReS_2$ flake was lifted from the $SiO_2$/Si substrate due to the higher adhesion strength of the polymer compared to the substrate. The resulting stack (glass/PDMS/2D_cl-PC/$ReS_2$) was then precisely aligned with a pre-selected $ReSe_2$ flake (bottom flake) on a separate $SiO_2$/Si substrate and brought into contact. Upon stacking, the stage temperature was increased to ~180 °C and maintained for 5 min to facilitate partial melting of the polymer, enabling the release and conformal stacking of $ReS_2$ onto the $ReSe_2$ flake, forming the intermediate structure (2D_cl-PC/$ReS_2$/$ReSe_2$/$SiO_2$/Si). Finally, the polymer layer (2D_cl-PC) was removed by dissolving it in chloroform, followed by rinsing with acetone and IPA, yielding a clean and well-defined $ReS_2$/$ReSe_2$ vertical heterostructure.

## 2.2. Tip-enhanced PL and Raman measurements

Tip-enhanced PL (TEPL) and Raman (TERS) measurements were performed using a confocal microscope (XPloRa, Horiba Scientific) coupled to a scanning probe microscope (OmegaScopeR, Horiba Scientific) with 638 nm cw laser excitation using an objective lens (NA = 0.9). In TEPL and TERS measurements, the laser was focused on a Au-coated AFM tip with the tip apex radius of ~10 nm. The polarization-resolved far-field PL and Raman measurements (without tip) were performed by focusing a 633 nm laser directly on the sample at normal incidence using LabRAM microscope (Horiba Scientific).

The schematic sketch of the TEPL/TERS experimental setup is shown in Figure S1 (Supplementary Materials). The radius of the laser focal spot was ~ 500 nm. Using a backscattering configuration with a 638 nm edge filter, the backscattered optical signals were collected and detected by a spectrometer with 600 gr/mm grating for PL and 1800 gr/mm grating for Raman, coupled to a CCD camera. The detailed setup of the TEPL/TERS experiments was previously described [34]. The angle between the incident laser optical axis and the horizontal sample plane was 25°. The angle between the tip and the sample plane was 78°. The incident light polarization was primarily along the tip axis with the in-plane component of the electric field E along the red dashed arrow in Figure 1d. The laser illumination of the Au tip results in the formation of a ~ 20 nm near-field hotspot corresponding to the tip apex diameter.

The sample was approached toward the stationary tip, with van der Waals (vdW) contact estimated at a TSD of ~ 0.3 nm using the previously described Lennard–Jones-based calibration [34]. After snap-in, piezo displacement includes cantilever deflection and possible deformation of the sample; it is not equivalent to a directly measured absolute change in tip–sample separation. Force was recorded simultaneously. The effective pressure was estimated from the force and an assumed circular area based on the 10 nm apex radius. During imaging, the sample was scanned laterally with the tip and laser stationary. All experiments were performed at room temperature under ambient conditions. The weak Au PL was used for tip–laser alignment and monitored before/after measurements; no significant changes were observed.

# 3. Results

## 3.1. Polarization-resolved far-field PL and Raman characterization

The $ReS_2/ReSe_2$ heterostructure (HS) was characterized by optical imaging, AFM imaging, and polarization-resolved far-field PL and Raman spectroscopy. Figure 1a shows a top-view schematic stacking diagram of the $ReS_2/ReSe_2$ HS with a 60º twisting angle. Figures 1b shows optical image of an isolated $ReSe_2$ flake and Figure 1c shows the $ReS_2/ReSe_2$ HS after the transfer and stack. Figure 1d shows the AFM height image of the $ReS_2/ReSe_2$ HS. Figure 1e shows AFM height profile from the location indicated by the white solid arrow in Figure 1d, which confirms the number of layers as 5L $ReSe_2$ and 15L $ReS_2$. The 60º twisting angle between the $ReSe_2$ and $ReS_2$ materials was confirmed by the polarized Raman measurements below.

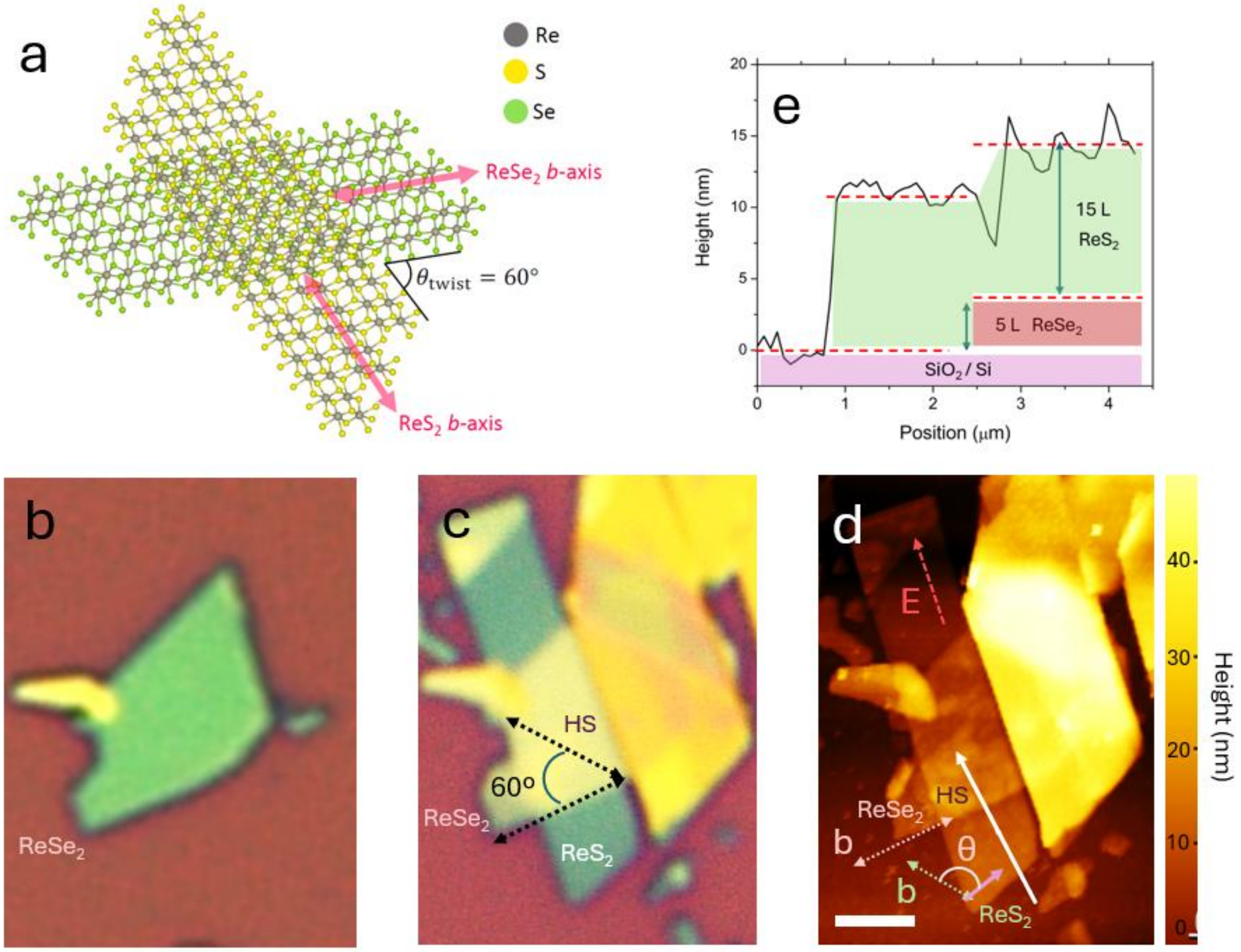

**Figure 1**. Structural characterization of a 15L/5L twisted $ReS_2/ReSe_2$ heterostructure (HS) on $SiO_2/Si$ substrate. (a) Top view sketch of $ReS_2/ReSe_2$ layered crystal. Optical images of (b) $ReSe_2$ crystal before transfer and (c) $ReS_2/ReSe_2$ HS with 60º twisting angle after transfer. (d) AFM height image of $ReS_2/ReSe_2$ with b-axes labeled by dotted arrows. Red dashed arrow shows the in-plane component of the electric field (E) polarization of the incident laser field in TEPL/TERS experiments. Polarization angle θ is defined relative to the double-sided purple arrow. Scale bar is 2 μm. (e) AFM height profile from the locations indicated by the white solid arrow in (d).

Figure 2 compares far-field PL from $ReSe_2$, $ReS_2$ and the HS. Measurements were performed at normal incidence in the parallel-polarization configuration, with $\theta$ defined relative to the double-sided purple arrow in Figure 1d. The spectra at $\theta = 120°$ (Figures 2a–c) were fitted with Gaussian components corresponding to $ReSe_2$ features $X_0^{se}$ (1.24 eV) and $X_1^{se}$ (1.30 eV), and $ReS_2$ excitons $X_1^{s}$ (1.48 eV), $X_2^{s}$ (1.51 eV) and $X_3^{s}$ (1.58 eV). An additional component at approximately 1.36 eV, not resolved in the isolated constituents under these conditions, was required for the HS fit. We denote it $X_{HX}$ (hybrid exciton). Its energy lies above the two observed $ReSe_2$ features and below the dominant $ReS_2$ excitons. It is therefore distinct from the lowest-energy interlayer exciton near 1.2 eV reported for twisted heterobilayers [5]. The 1.24 eV feature is also present in isolated $ReSe_2$, so it cannot be assigned uniquely to an interlayer exciton in this sample.

Polarization-resolved PL maps (Figures 2d–f) and Gaussian-component polar plots (Figures 2g,h and S2) provide additional evidence for the distinct character of $X_{HX}$. The fitted $X_{HX}$ maximum occurs near 30° (modulo 180°), compared with approximately −10° and 5° for $X_2^{s}$ in isolated $ReS_2$ and in the HS, respectively. The 1.30 eV $ReSe_2$ feature has maxima near 0° and 90° in isolated $ReSe_2$ and a predominantly two-lobed response near 10° in the HS. Thus, $X_{HX}$ shares a broadly two-lobed polarization response with $X_2^{s}$, but its axis is displaced and overlaps the polarization range of the HS $ReSe_2$ response. This is consistent with a mixed hybrid excitonic transition.

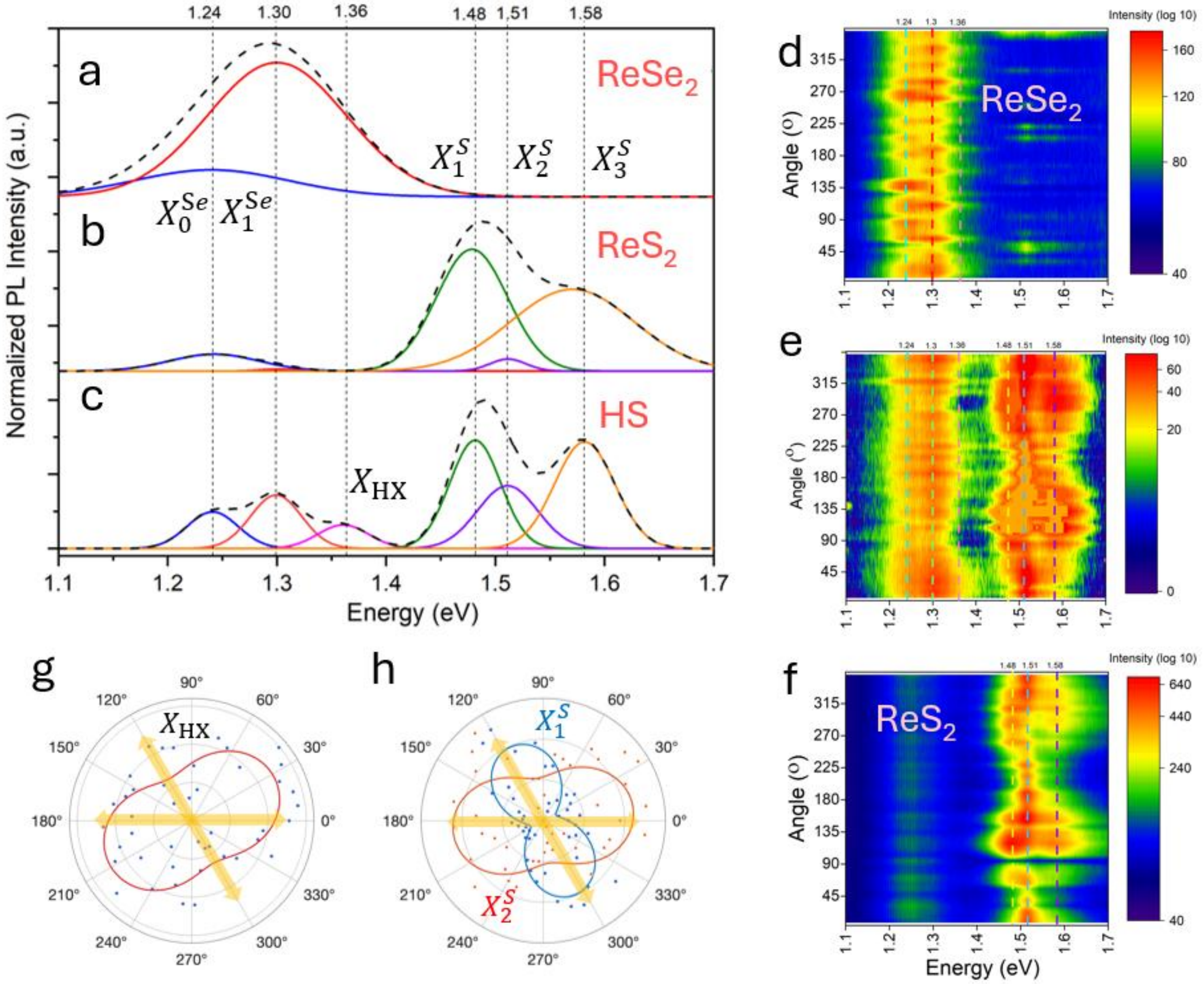

**Figure 2.** Polarization-resolved photoluminescence of the twisted $ReS_2/ReSe_2$ heterostructure. Fitted PL spectra (black dashed lines) and Gaussian components of (a) $ReSe_2$, (b) $ReS_2$ and (c) the HS at $\theta = 120°$. The fitted additional HS component $X_{HX}$ is at 1.36 eV. Polarization-angle-resolved PL spectra of (d) $ReSe_2$, (e) the HS and (f) $ReS_2$. (g) Polar plot of the 1.36 eV component and its fit; (h) polar plots and fits of the 1.48 and 1.51 eV $ReS_2$ features in the HS. Double-sided arrows indicate the b axes of $ReSe_2$ (horizontal) and $ReS_2$ (120°).

Polarization-resolved far-field Raman spectra were used to determine the relative crystallographic orientations and investigate vibrational couplings. The Raman response depends on excitation energy, polarization and the full mode-specific Raman tensor [35]. Both materials have $C_i$ point symmetry with 18 Raman-active $A_g$ modes. The 161 $cm^{-1}$ mode of $ReSe_2$ (Figure 3j) and 212 $cm^{-1}$ mode of $ReS_2$ (Figure S3c) were used as orientation markers [36]. Their fitted intensity extrema give b-axis directions of approximately 0° and 120°, respectively, corresponding to an acute relative angle of 60° between the chain axes.

The 161 $cm^{-1}$ spectral region contains contributions from both constituents (Figure S3b,f,i). Changes in its polar pattern can arise from superposition of the two anisotropic tensors, changes in their relative weights, or interlayer interactions. To examine relative spectral changes, we normalized the HS and $ReSe_2$ spectra to the $ReSe_2$ 125 $cm^{-1}$ mode and subtracted the latter (Figures 3a–c). Most prominent $ReSe_2$-specific features are suppressed in the residual, indicating that the $ReSe_2$ spectrum is approximately preserved after this normalization. Normalization to the $ReS_2$ 212 $cm^{-1}$ feature and subtraction of the $ReS_2$ reference (Figures 3d–f) leave residual structure near 161 and 212 $cm^{-1}$. A residual at the normalization mode indicates a difference in spectral shape (e.g., center frequency, linewidth or overlapping background), rather than a simple multiplicative intensity scaling. A peak shift or line-shape change is consistent with altered local interactions attributable to interlayer coupling.

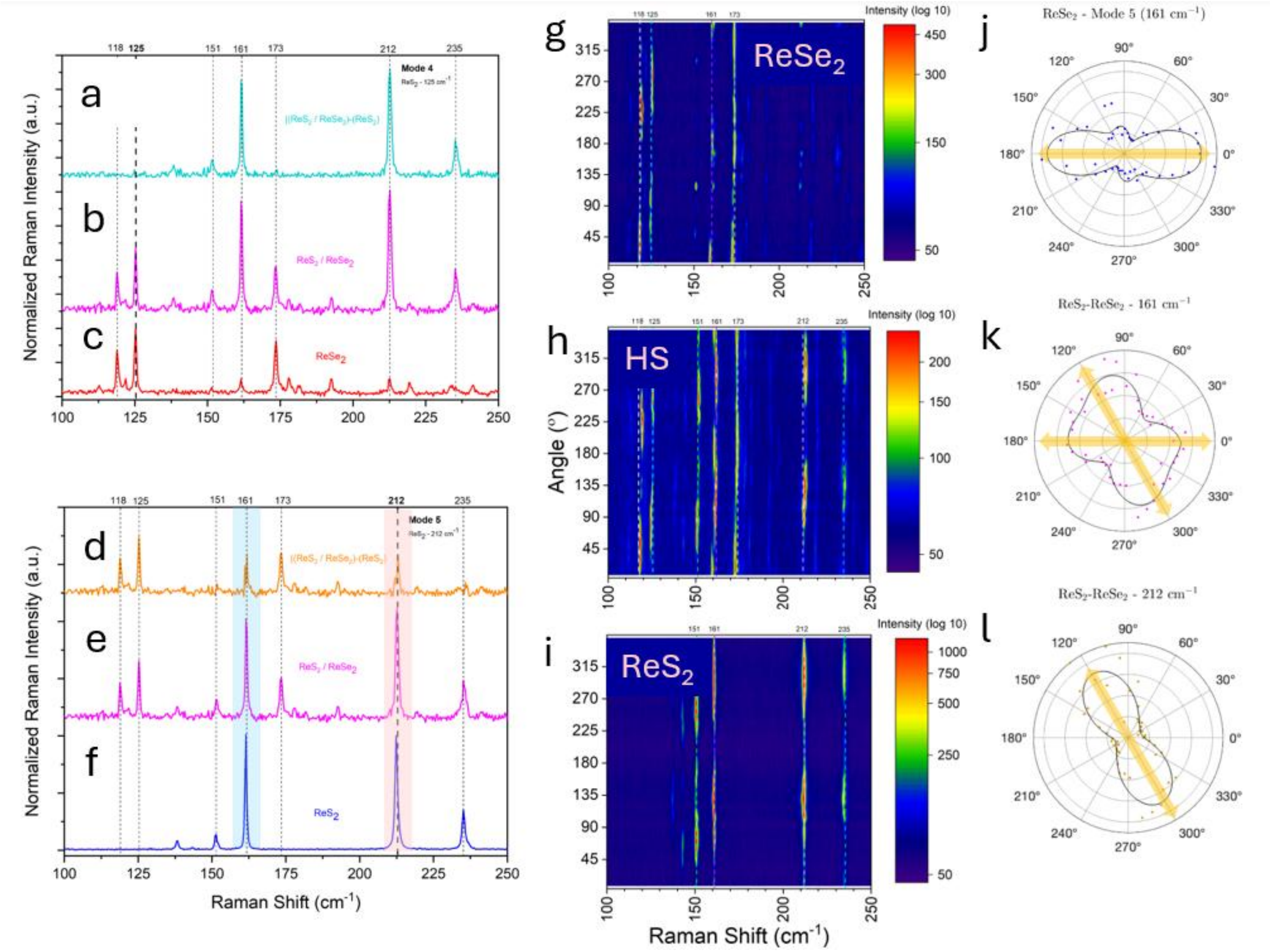

**Figure 3**. Raman spectroscopic characterization of crystallographic orientation and vibrational coupling in twisted $ReS_2/ReSe_2$ heterostructure. Far-field Raman spectra at $\theta = 120º$ polarization angle: (a) difference between $ReS_2/ReSe_2$ HS and $ReSe_2$ spectra normalized to 125 $cm^{-1}$ mode 4 of $ReSe_2$; (b) $ReS_2/ReSe_2$ and (c) $ReSe_2$ spectra normalized to mode 4 of $ReSe_2$; (d) difference between $ReS_2/ReSe_2$ HS and $ReS_2$ spectra normalized to 212 $cm^{-1}$ mode 5 of $ReS_2$; (e) $ReS_2/ReSe_2$ and (f) $ReS_2$ spectra normalized to mode 5 of $ReS_2$. 2D plots of polarization-angle-resolved Raman spectra of (g) $ReSe_2$, (i) $ReS_2$ and (h) $ReS_2/ReSe_2$. Polar plots of (j) 161 $cm^{-1}$ mode 5 of $ReSe_2$; (k) 161 $cm^{-1}$ and (l) 212 $cm^{-1}$ modes of $ReS_2/ReSe_2$ HS. Double sided yellow arrows show the directions of the b axes of $ReSe_2$ (horizontal) and $ReS_2$ (120º).

## 3.2. Near-field TEPL/TERS tip-sample distance dependence and imaging

The TEPL/TERS setup (Figure S1) was based on a commercial AFM–Raman platform [22,37]. The 638 nm laser was aligned on the apex of a stationary Au-coated tip while the sample was moved vertically for TSD measurements (Figures 4 and 6) and laterally for imaging (Figures 5 and 7). On approach the vdW contact is marked by a discontinuity in the force curve. We designate measurements before contact as the noncontact or classical regime (C) and those after snap-in as the contact or quantum regime (Q), where subnanometer-junction quantum tunneling effects may occur [12,20,25]. Figures 4a,b show PL spectra from isolated $ReS_2$ and the HS, respectively, as a function of the piezo position of the sample stage. The signal includes sample emission and the Au-tip background; the $X_2$ and $X_3$ $ReS_2$ components are the most useful for quantitative analysis under these conditions.

Representative spectra at one noncontact position (I) and two contact positions (II and III) were decomposed into Gaussian components (Figures 4c and S4). Figures 4d,e and S5 show the individual fitted $X_2$ and $X_3$ components for TSD dependence comparison. The following relative signal enhancement factors, $R = I_Q/I_C$, $H_r = I_{HS,r}/I_{ReS_2,r}$ ($r = C$ or $Q$), and $D = R_{HS}/R_{ReS_2} = H_Q/H_C$ describe contact/noncontact, heterostructure/pure-material and differential contrasts, respectively. Here, the corresponding integrated intensities are compared for specific TSDs and materials. Table 1 summarizes the relative signal enhancement factors for the $X_2$ and $X_3$ peaks at representative piezo positions in Figure 4 and Figure S5. The $X_2$ signal increases from I to III by factors of 1.36 in $ReS_2$ and 1.91 in the HS ($D = 1.41$). The HS is thus more contact responsive.

**Table 1.** Contact/noncontact PL band-integral ratios for the $X_2$ and $X_3$ peaks at representative piezo positions in Figure 4 and Figure S5. I: noncontact (classical); II: intermediate contact (quantum); III: deeper contact (quantum). HS: $ReS_2/ReSe_2$ heterostructure. D = (HS III/I)/($ReS_2$ III/I).

| PL signal | $ReS_2$ II/I | HS II/I | $ReS_2$ III/I | HS III/I | D |
| --- | --- | --- | --- | --- | --- |
| $X_2$ | 1.49 | 2.06 | 1.36 | 1.91 | 1.41 |
| $X_3$ | 1.52 | 1.51 | 1.61 | 1.72 | 1.07 |

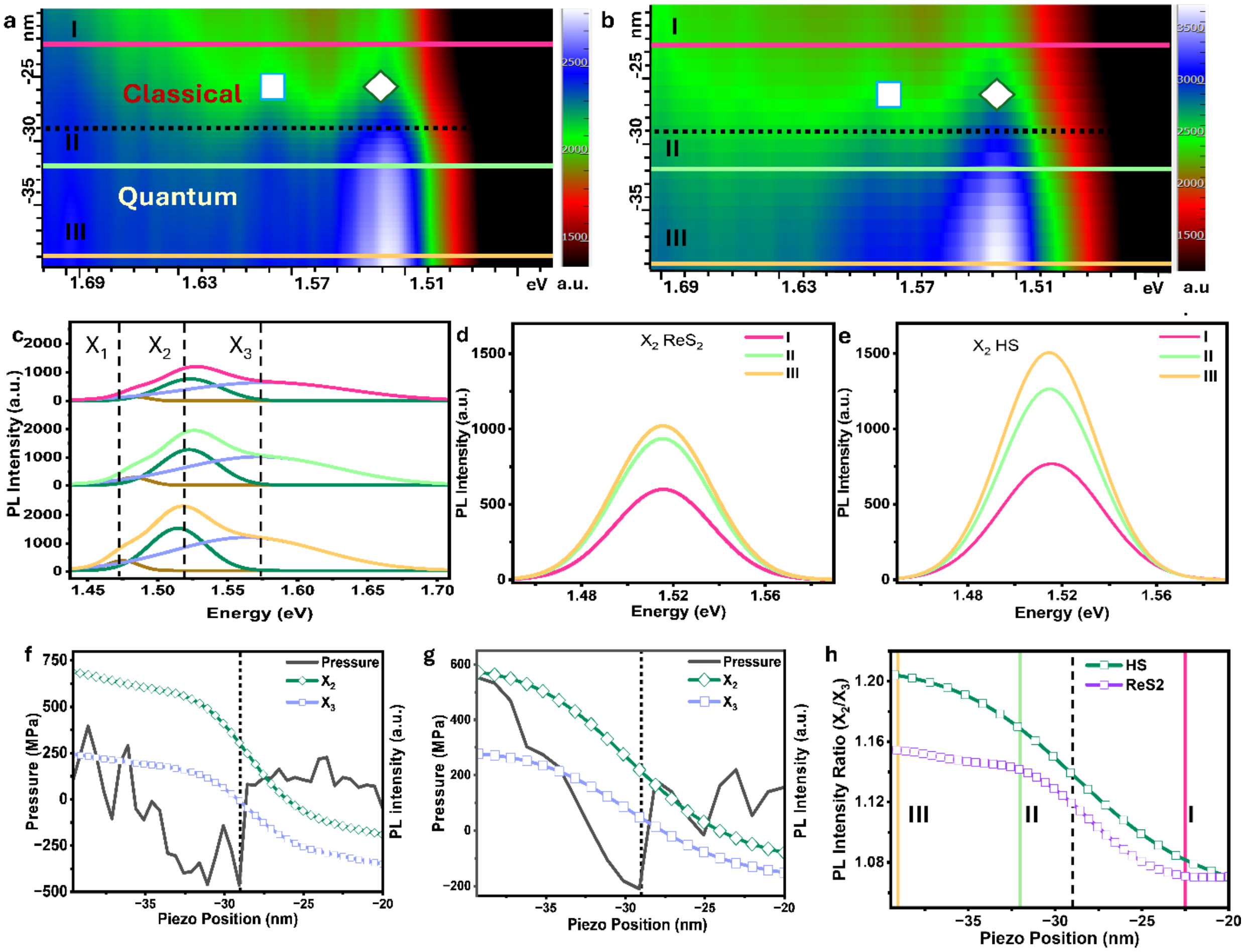

**Figure 4**. Tip–sample distance dependence of PL in the noncontact (classical, C) and contact (quantum, Q) regimes. Spectral maps of (a) isolated $ReS_2$ and (b) the HS as a function of piezo position (approach downwards). Dotted horizontal lines indicate estimated vdW contact. Lines I, II and III mark representative noncontact, intermediate-contact and selected deeper contact positions, respectively. (c) HS spectra and Gaussian components; (d,e) fitted $X_2$ components for $ReS_2$ and the HS. (f,g) Integrated $X_2$ and $X_3$ signal profiles and tip pressure for $ReS_2$ and the HS, respectively; (h) plotted $X_2/X_3$ signal ratio.

Integrated $X_2$ and $X_3$ TSD-dependent PL and pressure profiles are shown for $ReS_2$ and the HS in Figures 4f and 4g, respectively. PL intensity rise widths were estimated from sigmoidal fittings of these PL profiles as $I(z) = I_0 + A/[1 + \exp((z - z_0)/s)]$, with the 10–90% width of $2\ln(9)|s|$. Quantitative sigmoid analysis of integrated $X_2$ and $X_3$ PL components in isolated $ReS_2$ yielded transition widths of 8.2 and 8.1 nm, respectively, compared with 14.3 and 14.2 nm in the HS (Table 2). Consequently, both excitonic PL components exhibited a 1.75-fold sharper displacement-dependent response in isolated $ReS_2$. The broader transition in the HS may reflect modified tip-induced interlayer electronic interactions and an interplay of different enhancement mechanisms. Several TSD measurements were performed at different locations, and qualitatively similar results were observed.

**Table 2.** Sigmoid-derived 10–90% rise widths and relative rates of the $X_2$ and $X_3$ PL components in isolated $ReS_2$ and the $ReS_2/ReSe_2$ heterostructure (HS), from Figures 4f and 4g.

| PL peak | $ReS_2$ rise width (nm) | HS rise width (nm) | Relative rate ($ReS_2$/HS) |
| --- | --- | --- | --- |
| $X_2$ | 8.19 | 14.31 | 1.75 |
| $X_3$ | 8.13 | 14.16 | 1.74 |

Figure 5a illustrates possible contributions from Au-tip photoexcited-carrier injection and electronic transfer across the $ReSe_2/ReS_2$ interface. A type-II band alignment with electrons preferentially residing in $ReS_2$ has been reported for thicker $ReS_2/ReSe_2$ junctions [2]. Local pressure may modify the band edges, interlayer separation and exciton recombination, potentially promoting exciton or carrier redistribution. The different $X_2/X_3$ trends in Figure 4h are compatible with a mode-dependent response to contact and indicate potentially anisotropic funneling transport.

Distance-dependent PL creates an imaging contrast between tapping and contact operation. Tapping-mode and contact-mode signals were recorded at each pixel while scanning the sample over a 2 × 4 µm region with a step size of approximately 60 nm. The average tapping separation was approximately 20 nm, whereas the estimated contact separation was approximately 0.3 nm.

The near-field hotspot diameter was approximately 20 nm, but the 60 nm sampling interval limits the demonstrated map resolution. Figures 5d,e show integrated $X_2$ signals in tapping and contact, respectively; Figure 5f shows their difference. The topography (Figure 5b) identifies isolated $ReSe_2$, isolated $ReS_2$ and the HS.

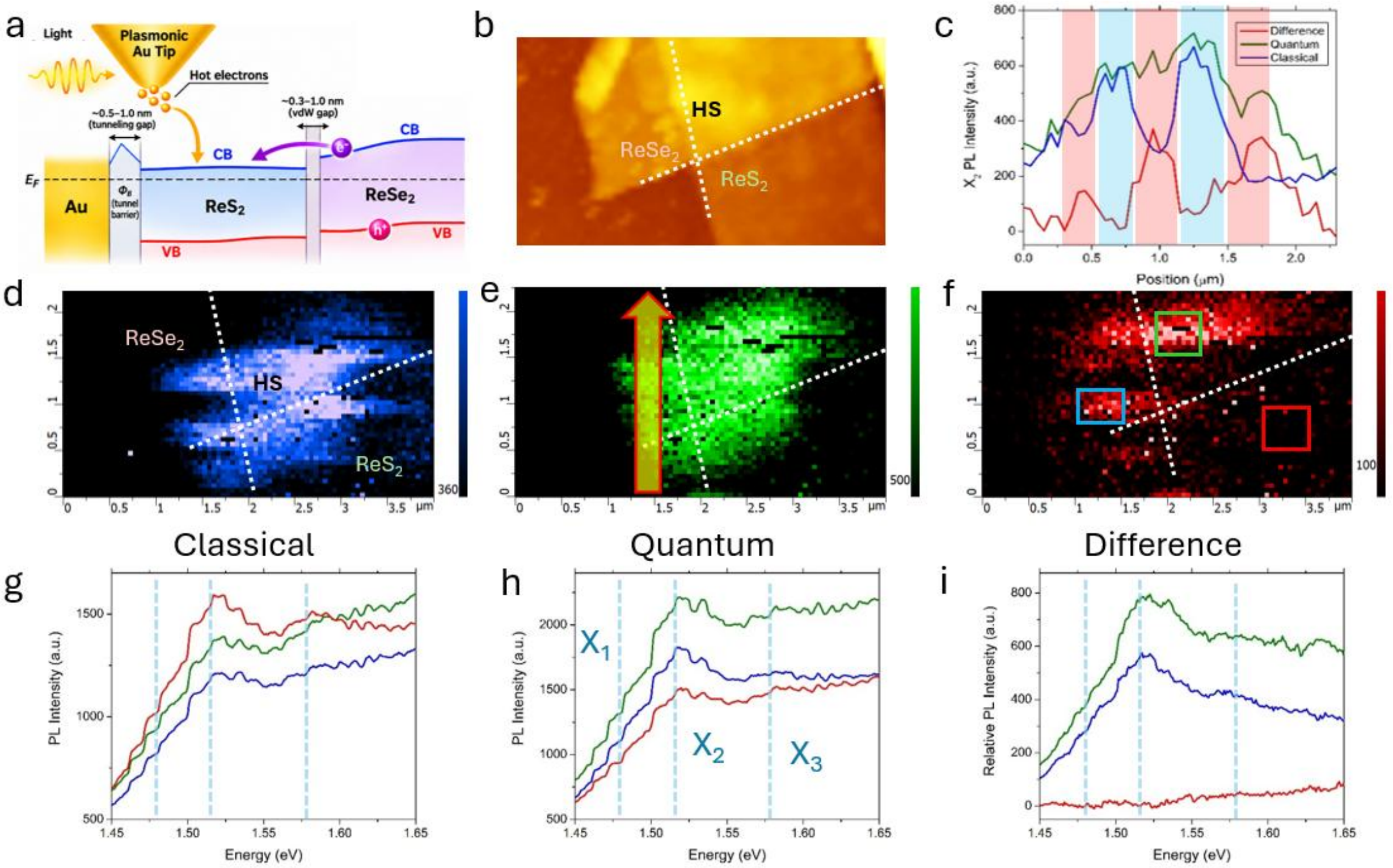

**Figure 5.** TEPL imaging of the $ReS_2/ReSe_2$ heterostructure in tapping (classical) and contact (quantum) regimes. (a) Conceptual energy diagram illustrating possible Au-tip hot-electron injection and interlayer electron transfer from $ReSe_2$ to $ReS_2$. (b) AFM height image; dotted lines delimit the constituents and HS. (d,e) Integrated $X_2$ maps in tapping and contact, respectively, and (f) their difference. (c) Integrated $X_2$ profiles along the arrow in (e); shaded regions highlight different tip-sample interaction regimes. Representative spectra (g,h) and contact-minus-tapping difference (i) from the locations marked in (f). Dashed lines locate the $ReS_2$ excitonic features.

The line profiles in Figure 5c show stronger spatial modulation in tapping mode than in contact mode. The contact-minus-tapping difference therefore anticorrelates with the tapping signal in several intervals. Variations in the tip junction, including adsorbate contamination, effective separation or local optical alignment, could modulate the electromagnetic field or a gap-sensitive injection pathway. The line profiles do not independently resolve these contributions, and contact may modify tip adsorbates and coupling. Nevertheless, the two-mode acquisition makes spatially varying junction response visible. As the tip scans the sample horizontally line-by-line from the bottom to the top of the TEPL image, it accumulates unavoidable contamination due to the ambient environmental conditions, which builds up a potential barrier in the tip-sample gap and affects the gap-sensitive electron injection process. The contamination level changes during the scan and occasionally reaches a critical level at which it detaches from the tip, effectively cleaning it. The dynamic tip-sample interaction switches the contribution of the hot electron injection mechanism on and off, allowing for the separation of the contributions from the different enhancement mechanisms.

The HS shows a stronger contact-minus-tapping PL signal than most of the isolated $ReS_2$ region in Figure 5f. Pressure-assisted interlayer redistribution is a possible explanation. A repeat scan showed qualitatively similar HS enhancement. $ReS_2$-like spectral intensity also extends onto the isolated $ReSe_2$ side of the interface. The apparent extent of approximately 500 nm in Figures 5d,e is comparable to the far-field focal-spot radius.

Next, we analyzed the distance-dependent Raman spectra for isolated $ReS_2$ and the HS (Figures 6a–d). The contact/noncontact area ratios are approximately 3.01, 1.62 and 2.12 for 161, 212 and 308 $cm^{-1}$ modes in $ReS_2$, and 2.38, 1.79 and 3.14 in the HS (Table 3). The 412 $cm^{-1}$ band is noise-limited in noncontact regime. Using three times the standard deviation ($3\sigma$) of the chord-subtracted areas at four classical positions as a detection-threshold denominator gives noise-limited Q/C estimates of 1.26 for $ReS_2$ and 2.61 for the HS. At the same threshold, HS/$ReS_2$ $C = 0.65$ and $D = 2.06$ are noise-based estimates. The corresponding HS/$ReS_2$ median contact-area ratios are 1.61, 1.33, 1.94 and 1.35. The measured mode-dependent response indicates polarization-sensitive chemical enhancement mechanism.

**Table 3**. Contact/noncontact Raman area ratios. Starred 410 $cm^{-1}$ entries use $3\sigma$ thresholds instead of measured classical areas.

| Shift ($cm^{-1}$) | $ReS_2$ Q/C | HS Q/C | HS/$ReS_2$ C | HS/$ReS_2$ Q | D |
| --- | --- | --- | --- | --- | --- |
| 161 | 3.01 | 2.38 | 2.04 | 1.61 | 0.79 |
| 212 | 1.62 | 1.79 | 1.21 | 1.33 | 1.10 |
| 308 | 2.12 | 3.14 | 1.31 | 1.94 | 1.48 |
| 410* | 1.26* | 2.61* | 0.65* | 1.35 | 2.06* |

*For 410 $cm^{-1}$, C is replaced by the material-specific classical $3\sigma$ threshold. Q/C, HS/$ReS_2$ C and D are therefore noise-based estimates.

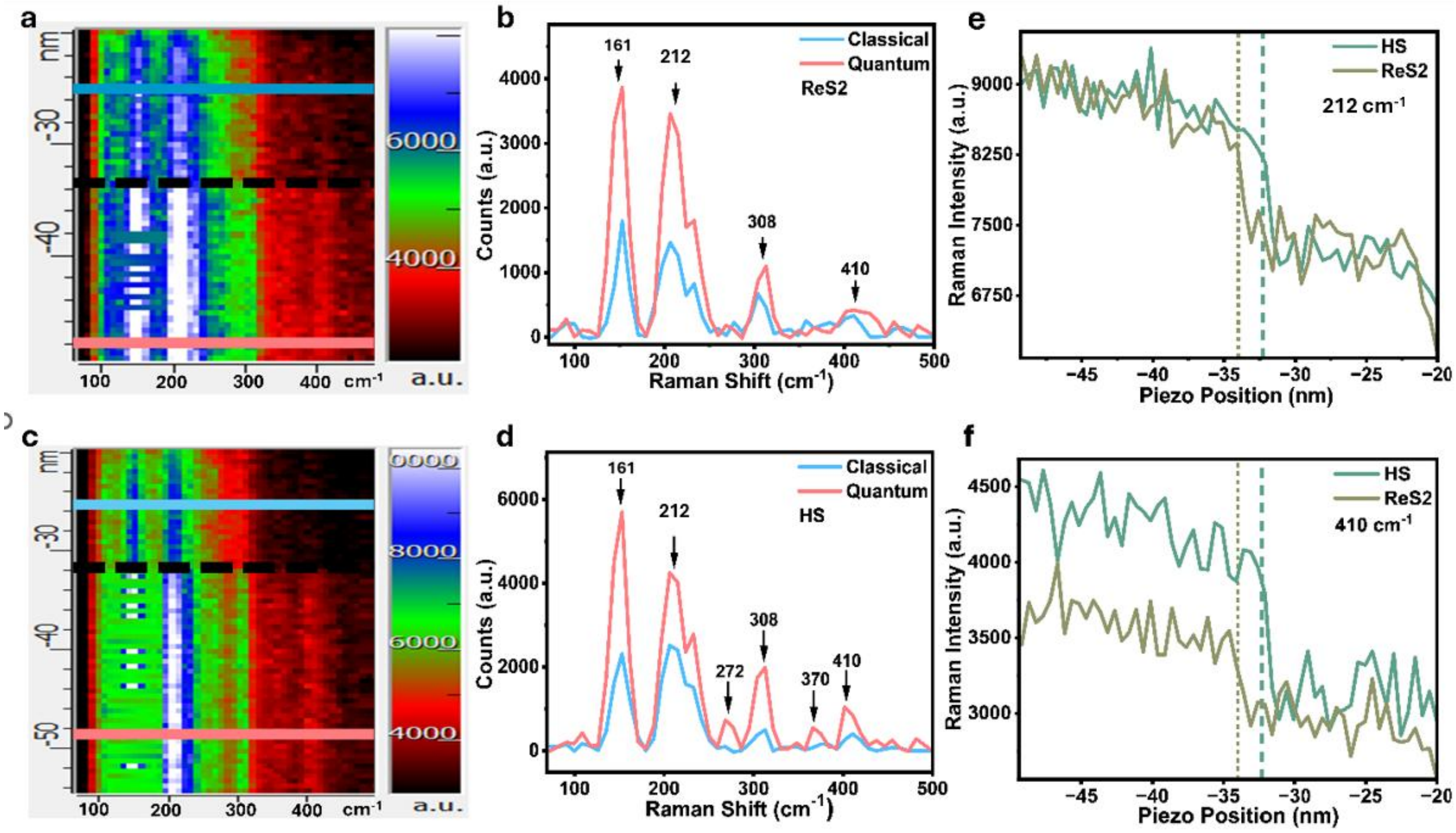

**Figure 6**. Tip–sample distance dependence of Raman scattering in the noncontact (classical) and contact (quantum) regimes. Spectral maps of (a) isolated $ReS_2$ and (c) the HS as a function of piezo position (approach downwards). Dashed horizontal lines indicate vdW contact; blue and red lines identify the noncontact and contact spectra shown in (b) and (d). Integrated signal profiles of the (e) 212 and (f) 410 $cm^{-1}$ modes in both samples. Vertical dashed lines mark their respective vdW contacts.

TERS imaging was performed in tapping (classical) and contact (quantum) regimes using the same TSD parameters as in the TEPL imaging described above. Figure 7 shows the nanoscale TERS imaging of the $ReS_2/ReSe_2$ heterostructure in the contact regime. TERS images in Figures 7c – 7e were obtained by integrating the 161 $cm^{-1}$, 212 $cm^{-1}$, and 410 $cm^{-1}$ signals in the highlighted spectral modes shown in Figure 7b. The 212 $cm^{-1}$ mode TERS map shows a uniform distribution in both areas of the isolated $ReS_2$ and in the $ReS_2/ReSe_2$ HS (Figure 7d). On the other hand, the 161 $cm^{-1}$ (Figure 7e) and 410 $cm^{-1}$ (Figure 7c) distributions are localized in the HS region. The 410 $cm^{-1}$ mode enhancement in Figure 7c indicates the contribution of the out-of-plane charge transfer mechanism and provides detailed information about the nanoscale heterogeneous tip-induced vibrational coupling in $ReS_2/ReSe_2$ heterostructure.

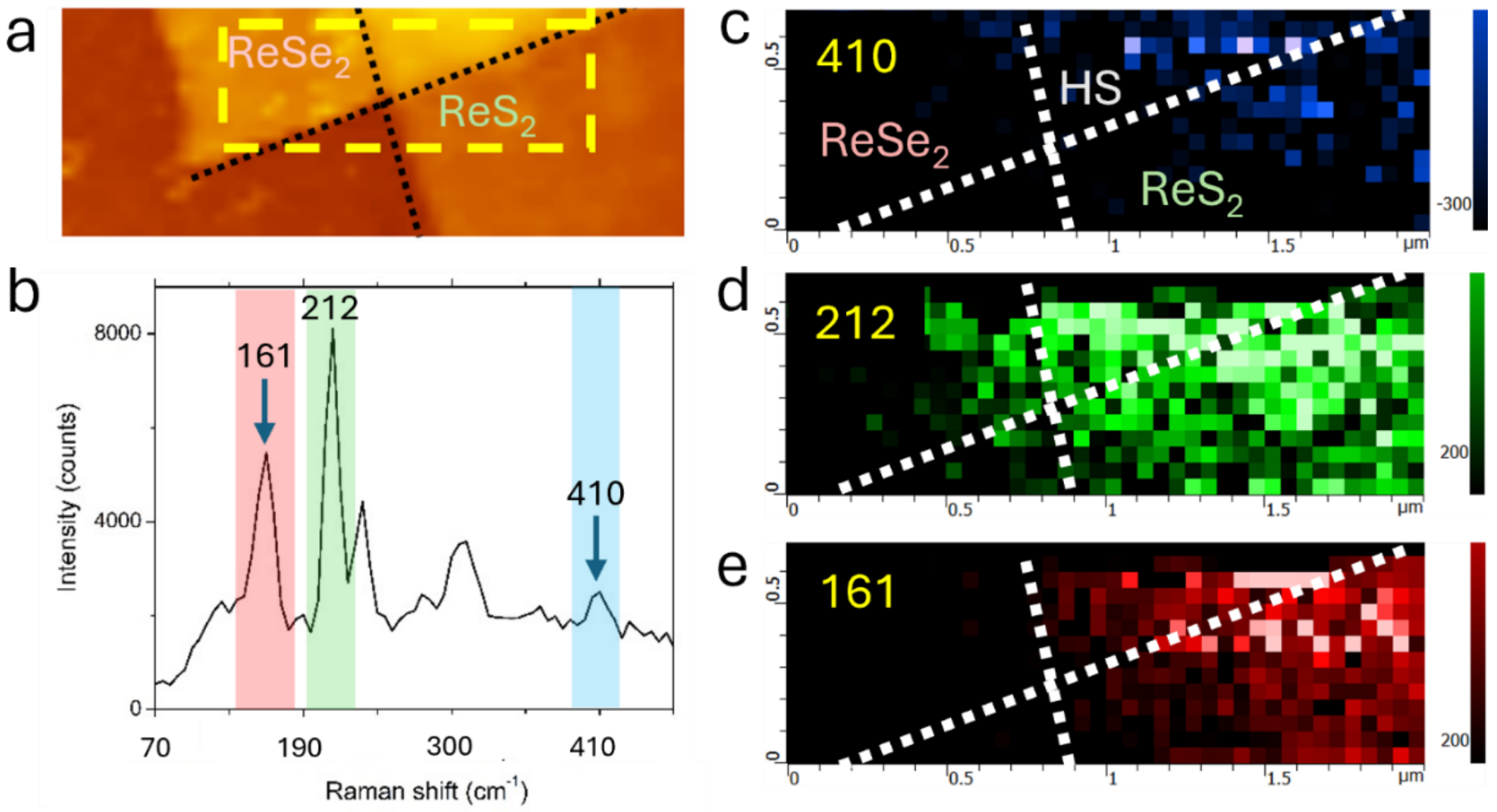

**Figure 7.** Contact-mode TERS imaging. (a) AFM height image with the scanned Raman region outlined; dotted lines delimit the HS and isolated flakes. (b) Representative HS spectrum in contact. Shaded intervals indicate the integration windows around 161, 212 and 410 $cm^{-1}$. Corresponding maps of the integrated (c) 410, (d) 212 and (e) 161 $cm^{-1}$ signals.

# 4. Discussion

The complementary PL and Raman responses reveal contact-dependent optical contrast. The HS has stronger PL contact/noncontact contrast than isolated $ReS_2$. Raman signals at 308 and 410 $cm^{-1}$ are larger in the HS than in isolated $ReS_2$. These results give strong evidence for the chemical enhancement. Differences in the dielectric response, elastic deformation, field polarization and anisotropic Raman tensors remain plausible contributions.

The 1.36 eV PL component deserves particular attention. Recent studies report interlayer excitons near 1.2 eV and twist-dependent modulation in $ReS_2/ReSe_2$ heterobilayers [5]. Our multilayer sample differs in thickness and local dielectric environment. The higher-energy 1.36 eV component and its two-lobed polarization response suggest an excitonic state influenced by the interlayer coupling, potentially involving hybridization, strain or modified screening. The 1.24 eV component is ambiguous because it also occurs in isolated $ReSe_2$.

The 410 $cm^{-1}$ signal is compatible with a high-frequency first-order $ReS_2$ phonon in previous calculations and strain-dependent Raman studies [7,35]. Tip-localized anisotropic near-field can selectively probe different tensor elements, and the high-frequency S-dominated modes may respond sensitively to local bonding and charge redistribution. The 410 $cm^{-1}$ band is a candidate contact-sensitive vibrational marker for interlayer coupling in HS.

The schematic in Figure 5a depicts a plausible pressure-sensitive band-alignment picture. Photoexcited carriers in Au may enter $ReS_2$, and charge redistribution across a type-II interface may change carrier populations [2,20,25]. At the same time, contact may change the optical mode volume, radiative and nonradiative decay rates, and exciton energies; PL is proportional to both generation and radiative yield. TERS depends on the local optical fields at excitation and Stokes frequencies and on the Raman susceptibility. A charge-transfer contribution would modify the latter, potentially in a strongly mode-selective fashion [33]. The presented TSD and imaging measurements partially separate these quantum plasmonic, electromagnetic and chemical components.

## 5. Conclusion

Polarization-resolved far-field spectroscopy combined with the correlated AFM/TEPL/TERS measurements reveal compelling evidence of electronic and vibrational couplings in a 60°-twisted $ReS_2/ReSe_2$ heterostructure. The additional PL feature at 1.36 eV suggests strong signature of coupling-related hybrid excitonic transition. Nanoscale TEPL imaging establishes an enhanced contact-induced $X_2$-region PL response in the HS sample. High-frequency Raman measurements under tip-contact study reveals additional features near 308 and 410 $cm^{-1}$, which are highly enhanced in HS sample compared to the intrinsic 2D crystals. These results collectively indicate that tip-controlled mechanical and optical interactions provide complementary electronic and vibrational contrast that can be used for nanoscale imaging of interlayer interactions in 2D heterostructures. These results reveal a pathway to control and investigate the interlayer carrier transfer, hot-electron injection and quantum tunneling through localized plasmonic-tip interaction in van der Waals heterostructure for potential optoelectronic applications.

## 6. Acknowledgements

Heterostructure fabrication was carried out at Jackson State University supported by the U.S. Department of Energy, Office of Science Basic Energy Sciences program under Award Number DE-SC0024072. Materials growth was supported by NSF-PREM through NSF-DMR-2423854 and The HBCU CHIPS Network NSF award # 2435570.

## 7. References

[1] B. Aslan, D. A. Chenet, A. M. van der Zande, J. C. Hone, and T. F. Heinz, Linearly Polarized Excitons in Single- and Few-Layer ReS2 Crystals, ACS Photonics **3**, 96 (2016).

[2] S.-H. Jo, H. W. Lee, J. Shim, K. Heo, M. Kim, Y. J. Song, and J.-H. Park, Highly Efficient Infrared Photodetection in a Gate-Controllable Van der Waals Heterojunction with Staggered Bandgap Alignment, Adv. Sci. **5**, 1700423 (2018).

[3] S. Tongay et al., Monolayer behaviour in bulk ReS2 due to electronic and vibrational decoupling, Nat. Commun. **5**, 3252 (2014).

[4] M. van der Laan et al., Stacking-Order-Dependent Excitonic Properties Reveal Interlayer Interactions in Bulk ReS2, ACS Photonics **10**, 3115 (2023).

[5] K. P. Dhakal et al., Twist-Tunable Interlayer Excitons in Anisotropic ReS2/ReSe2 Heterostructures, ACS Nano **20**, 30779 (2026).

[6] K.-D. Park, O. Khatib, V. Kravtsov, G. Clark, X. Xu, and M. B. Raschke, Hybrid Tip-Enhanced Nanospectroscopy and Nanoimaging of Monolayer WSe2 with Local Strain Control, Nano Lett. **16**, 2621 (2016).

[7] I. Niehues, T. Deilmann, J. Kutrowska-Girzycka, A. Taghizadeh, L. Bryja, U. Wurstbauer, R. Bratschitsch, and J. Jadczak, Uniaxial strain tuning of Raman spectra of a ${\mathrm{ReS}}_{2}$ monolayer, Phys. Rev. B **105**, 205432 (2022).

[8] Z. Wang et al., Giant photoluminescence enhancement in tungsten-diselenide–gold plasmonic hybrid structures, Nat. Commun. **7**, 1 (2016).

[9] H. Lee, D. Y. Lee, M. G. Kang, Y. Koo, T. Kim, and K.-D. Park, Tip-enhanced photoluminescence nano-spectroscopy and nano-imaging, Nanophotonics **9**, 3089 (2020).

[10] K. Kneipp, M. Moskovits, and H. Kneipp, *Surface-Enhanced Raman Scattering: Physics and Applications* (Springer Science & Business Media, 2006).

[11] S. Schlücker, *Surface Enhanced Raman Spectroscopy: Analytical, Biophysical and Life Science Applications* (John Wiley & Sons, 2011).

[12] Z. He et al., Quantum plasmonic control of trions in a picocavity with monolayer WS2, Sci. Adv. **5**, eaau8763 (2019).

[13] D. V. Voronine, G. Lu, D. Zhu, and A. Krayev, Tip-Enhanced Raman Scattering of MoS2, IEEE J. Sel. Top. Quantum Electron. **23**, 138 (2017).

[14] Y. Lee, S. Park, H. Kim, G. H. Han, Y. H. Lee, and J. Kim, Characterization of the structural defects in CVD-grown monolayered MoS2 using near-field photoluminescence imaging, Nanoscale **7**, 11909 (2015).

[15] W. Bao et al., Visualizing nanoscale excitonic relaxation properties of disordered edges and grain boundaries in monolayer molybdenum disulfide, Nat. Commun. **6**, 7993 (2015).

[16] W. Su, N. Kumar, S. Mignuzzi, J. Crain, and D. Roy, Nanoscale mapping of excitonic processes in single-layer MoS2 using tip-enhanced photoluminescence microscopy, Nanoscale **8**, 10564 (2016).

[17] Y. Lee, S. J. Yun, Y. Kim, M. S. Kim, G. H. Han, A. K. Sood, and J. Kim, Near-field spectral mapping of individual exciton complexes of monolayer WS2 correlated with local defects and charge population, **9**, 2272 (2017).

[18] A. Krayev et al., Dry Transfer of van der Waals Crystals to Noble Metal Surfaces To Enable Characterization of Buried Interfaces, ACS Appl. Mater. Interfaces **11**, 38218 (2019).

[19] A. Krayev, J. F. Schultz, N. Jiang, S. Goswami, A. Tempez, S. Ambardar, D. V. Voronine, N. Kumar, K. Yao, and S. Zhang, *Near-Field Nanospectroscopy and Tip-Enhanced Raman Spectroscopy (TERS)*, in *Nanoscopy and Nanospectroscopy* (CRC Press, 2023), pp. 131–252.

[20] C. Tang, Z. He, W. Chen, S. Jia, J. Lou, and D. V. Voronine, Quantum plasmonic hot-electron injection in lateral WSe2\textbackslashMoSe2 heterostructures, Phys. Rev. B **98**, 041402 (2018).

[21] W. Xue, P. K. Sahoo, J. Liu, H. Zong, X. Lai, S. Ambardar, and D. V. Voronine, Nano-optical imaging of monolayer MoSe2-WSe2 lateral heterostructure with subwavelength domains, J. Vac. Sci. Technol. A **36**, 05G502 (2018).

[22] P. K. Sahoo, H. Zong, J. Liu, W. Xue, X. Lai, H. R. Gutiérrez, and D. V. Voronine, Probing nano-heterogeneity and aging effects in lateral 2D heterostructures using tip-enhanced photoluminescence, Opt. Mater. Express **9**, 1620 (2019).

[23] S. Ambardar, R. Kamh, Z. H. Withers, P. K. Sahoo, and D. V. Voronine, Coupling nanobubbles in 2D lateral heterostructures, Nanoscale **14**, 8050 (2022).

[24] A. Albagami, S. Ambardar, H. Hrim, P. K. Sahoo, Y. Emirov, H. R. Gutiérrez, and D. V. Voronine, Tip-Enhanced Photoluminescence of Freestanding Lateral Heterobubbles, ACS Appl. Mater. Interfaces **14**, 11006 (2022).

[25] S. Ambardar, Z. H. Withers, J. Liu, X. Lai, A. Albagami, A. Zhukova, P. F. Capelli, P. K. Sahoo, and D. V. Voronine, Quantum plasmonic two-dimensional WS 2 –MoS 2 heterojunction, Nanoscale **15**, 7318 (2023).

[26] N. J. Halas, S. Lal, W.-S. Chang, S. Link, and P. Nordlander, Plasmons in Strongly Coupled Metallic Nanostructures, Chem. Rev. **111**, 3913 (2011).

[27] J. Zuloaga, E. Prodan, and P. Nordlander, Quantum Description of the Plasmon Resonances of a Nanoparticle Dimer, Nano Lett. **9**, 887 (2009).

[28] K. J. Savage, M. M. Hawkeye, R. Esteban, A. G. Borisov, J. Aizpurua, and J. J. Baumberg, Revealing the quantum regime in tunnelling plasmonics, Nature **491**, 574 (2012).

[29] R. Esteban, A. G. Borisov, P. Nordlander, and J. Aizpurua, Bridging quantum and classical plasmonics with a quantum-corrected model, Nat. Commun. **3**, ncomms1806 (2012).

[30] J. A. Scholl, A. García-Etxarri, A. L. Koh, and J. A. Dionne, Observation of Quantum Tunneling between Two Plasmonic Nanoparticles, Nano Lett. **13**, 564 (2013).

[31] M. S. Tame, K. R. McEnery, Ş. K. Özdemir, J. Lee, S. A. Maier, and M. S. Kim, Quantum plasmonics, Nat. Phys. **9**, 329 (2013).

[32] V. Kravtsov, S. Berweger, J. M. Atkin, and M. B. Raschke, Control of Plasmon Emission and Dynamics at the Transition from Classical to Quantum Coupling, Nano Lett. **14**, 5270 (2014).

[33] H. N. Hrim, S. Ambardar, A. Albagami, S. Mendenhall, M. T. Trinh, and D. V. Voronine, Switching from electromagnetic to chemical mechanism in quantum plasmonic tip-induced graphene oxide enhanced Raman scattering, Phys. Rev. B **106**, 035410 (2022).

[34] Y. Zhang, D. V. Voronine, S. Qiu, A. M. Sinyukov, M. Hamilton, Z. Liege, A. V. Sokolov, Z. Zhang, and M. O. Scully, Improving resolution in quantum subnanometre-gap tip-enhanced Raman nanoimaging, Sci. Rep. **6**, 25788 (2016).

[35] A. McCreary, J. R. Simpson, Y. Wang, D. Rhodes, K. Fujisawa, L. Balicas, M. Dubey, V. H. Crespi, M. Terrones, and A. R. Hight Walker, Intricate Resonant Raman Response in Anisotropic ReS2, Nano Lett. **17**, 5897 (2017).

[36] Y. Choi, K. Kim, S. Y. Lim, J. Kim, J. M. Park, J. H. Kim, Z. Lee, and H. Cheong, Complete determination of the crystallographic orientation of ReX2 (X = S, Se) by polarized Raman spectroscopy, Nanoscale Horiz. **5**, 308 (2020).

[37] A. Barua, M. Cothrine, S. Knapp, S. Mozaffari, N. Pradhan, D. Mandrus, D. Karaiskaj, and D. V. Voronine, Photoluminescence and Raman Enhancement by Edge Plasmons in MnPS3, J. Phys. Chem. C **128**, 6401 (2024).

# Supplementary Materials

# Tip-enhanced vibrational and electronic coupling in a twisted $ReS_2/ReSe_2$ heterostructure

Sean Knapp[1], Yasinthara M. Wadumesthri[1], Ravinder Sharma[2,3], Roshan Padhan[4], Nihar R. Pradhan[4], Humberto Rodriguez Gutierrez[1], Denis Karaiskaj[1] and Dmitri V. Voronine[2,*]

*[1]Department of Physics, University of South Florida, Tampa, FL, 33620, USA*

*[2]NanoScience Technology Center, University of Central Florida, Orlando, FL, 32826, USA*

*[3]Department of Physics, University of Central Florida, Orlando, Florida, USA, 32816*

*[4]Layered Materials and Device Physics Laboratory, Department of Chemistry, Physics and Atmospheric Science, Jackson State University, Jackson, MS 39217, USA*

[*]*Corresponding author: dmitri.voronine@gmail.com*

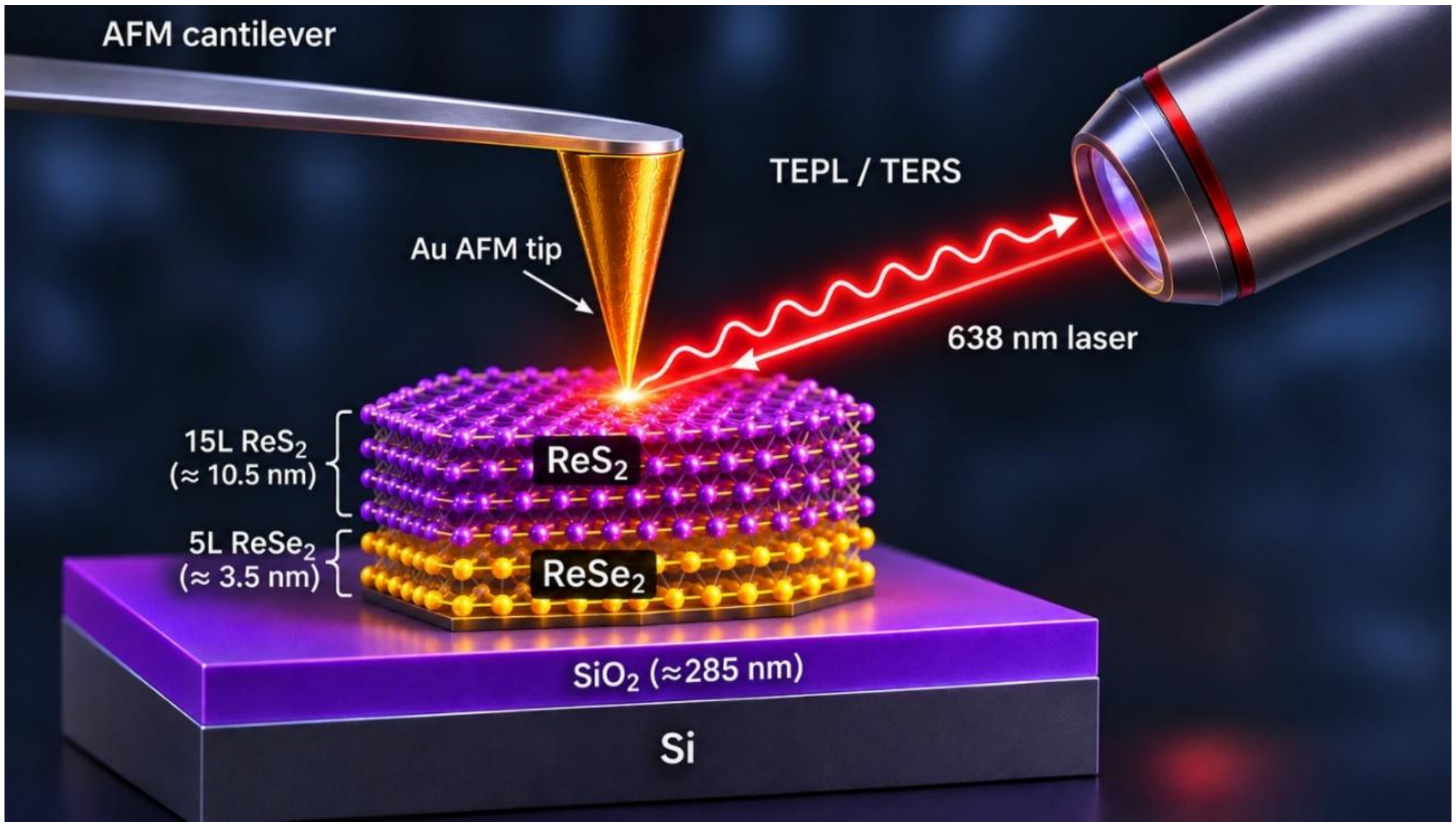

**Figure S1**. Schematic sketch of the TEPL/TERS experimental setup.

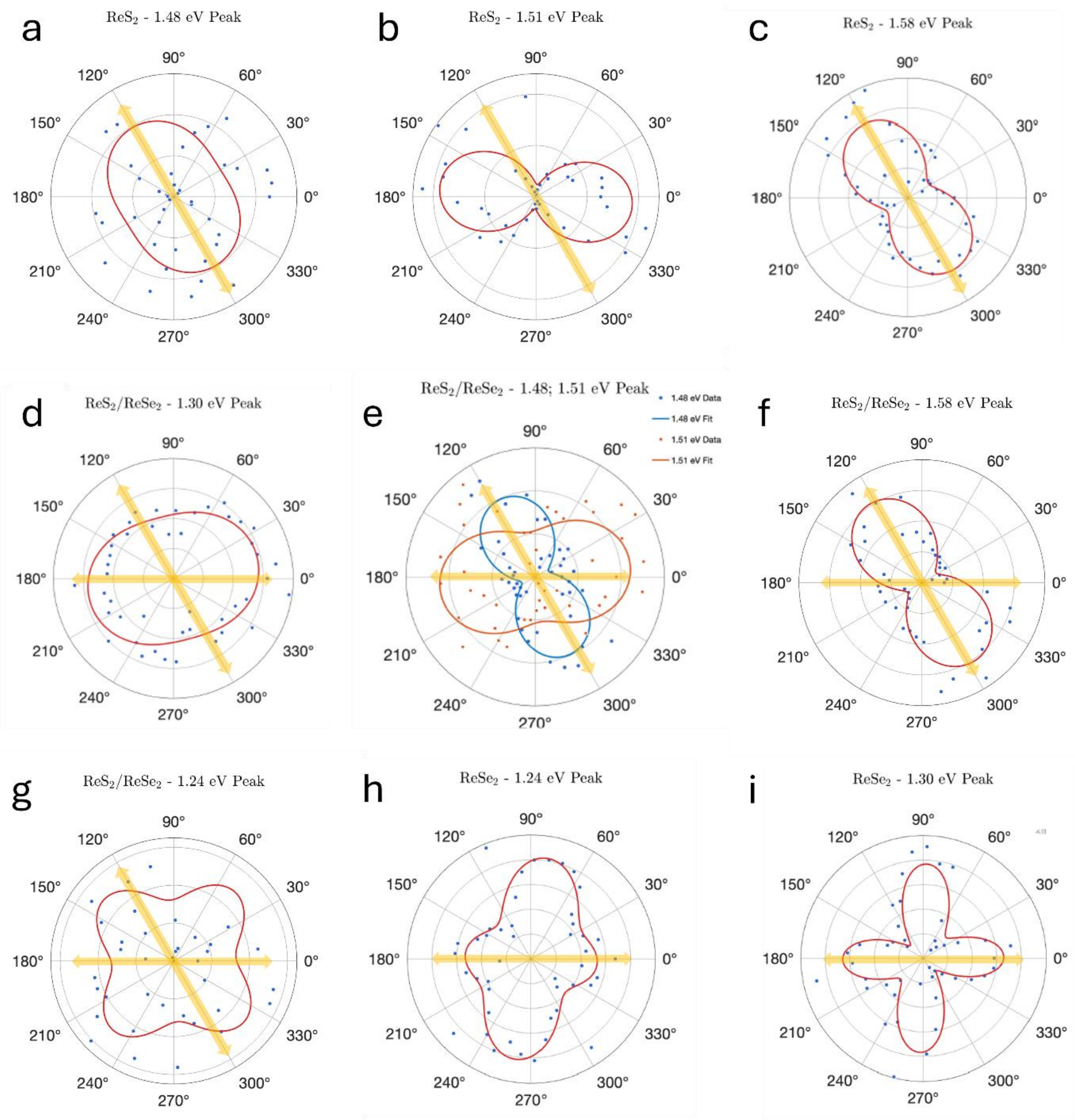

**Figure S2.** Fitted PL polar plots for (a–c) isolated $ReS_2$, (d–g) the $ReS_2/ReSe_2$ HS, and (h,i) isolated $ReSe_2$. Double-sided arrows indicate the b-axis directions of $ReSe_2$ (horizontal) and $ReS_2$ (120°).

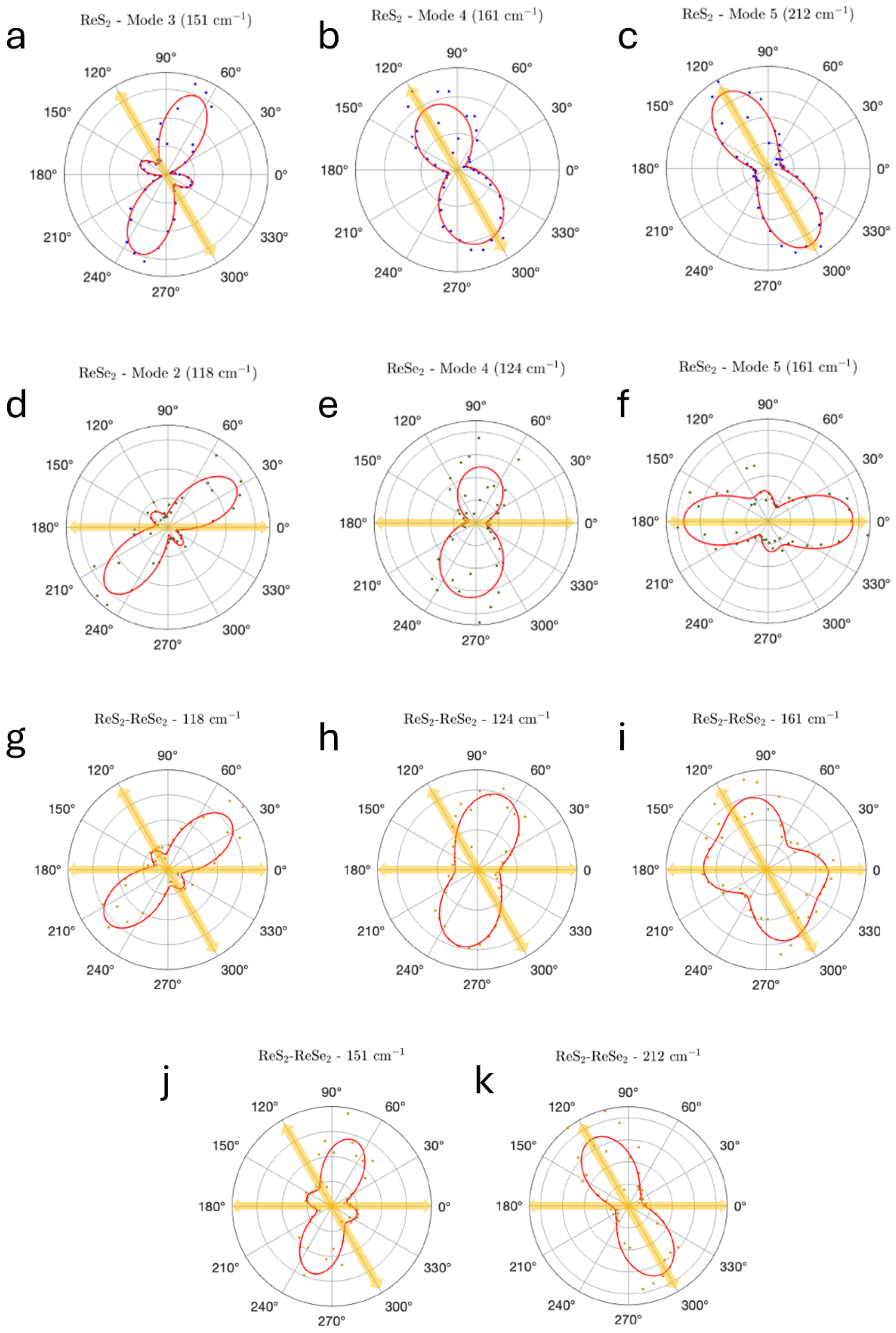

**Figure S3.** Fitted Raman polar plots for (a–c) isolated $ReS_2$, (d–f) isolated $ReSe_2$ and (g–k) the $ReS_2$/$ReSe_2$ HS. The arrows indicate the b-axis directions.

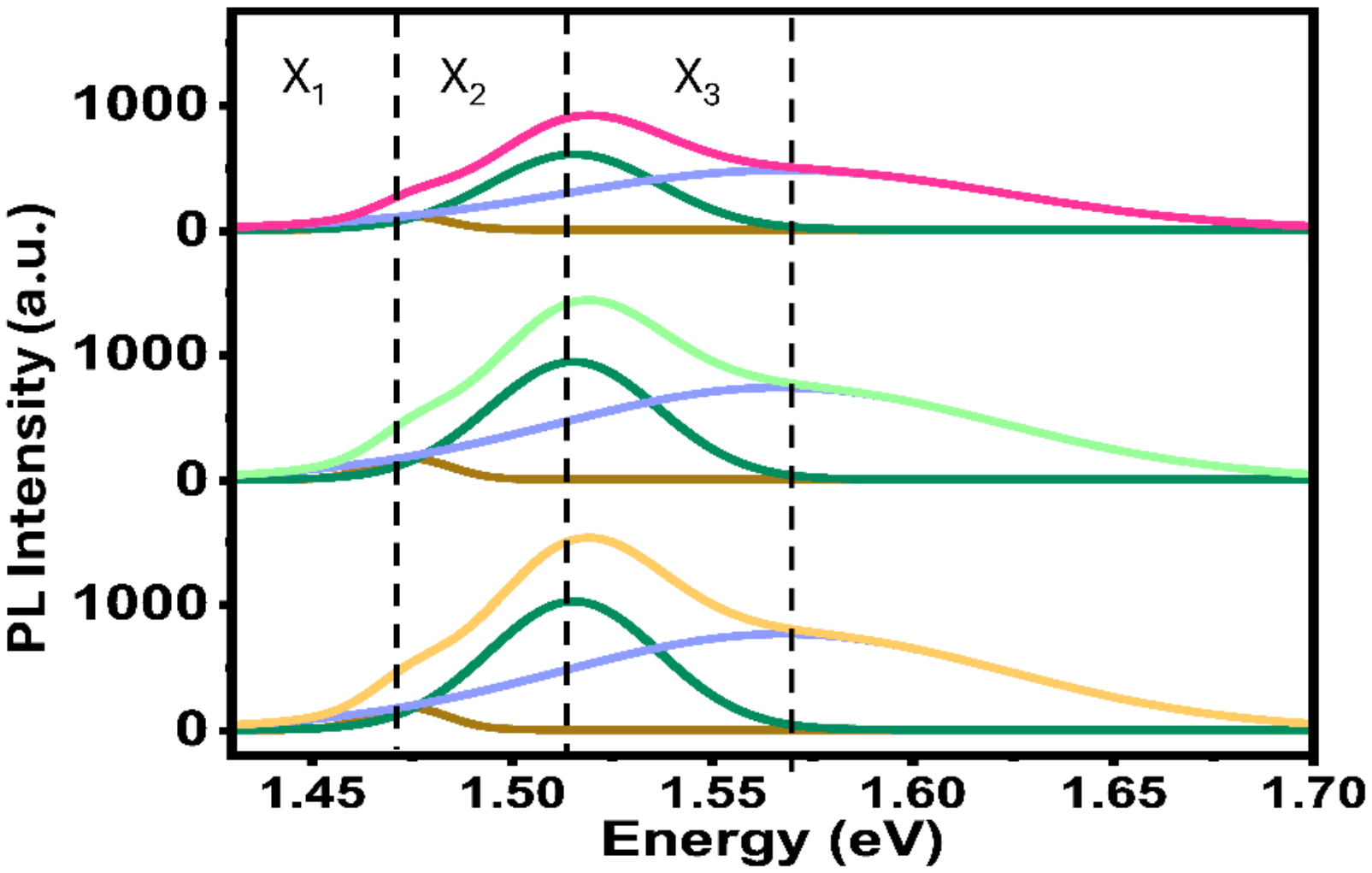

**Figure S4**. Representative $ReS_2$ PL spectra with individual Gaussian components at the noncontact (I), intermediate contact (II) and selected deeper contact (III) piezo positions.

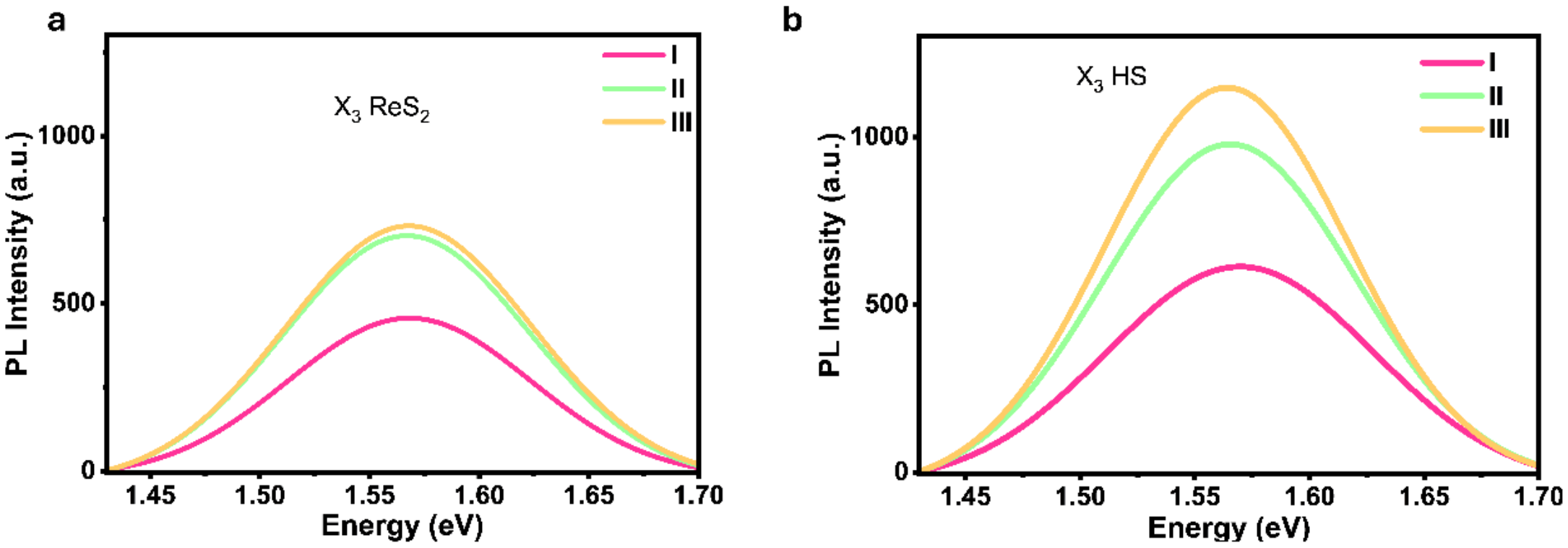

**Figure S5.** Gaussian fits of the $X_3$ $ReS_2$ PL component for (a) isolated $ReS_2$ and (b) the HS at positions I, II and III.

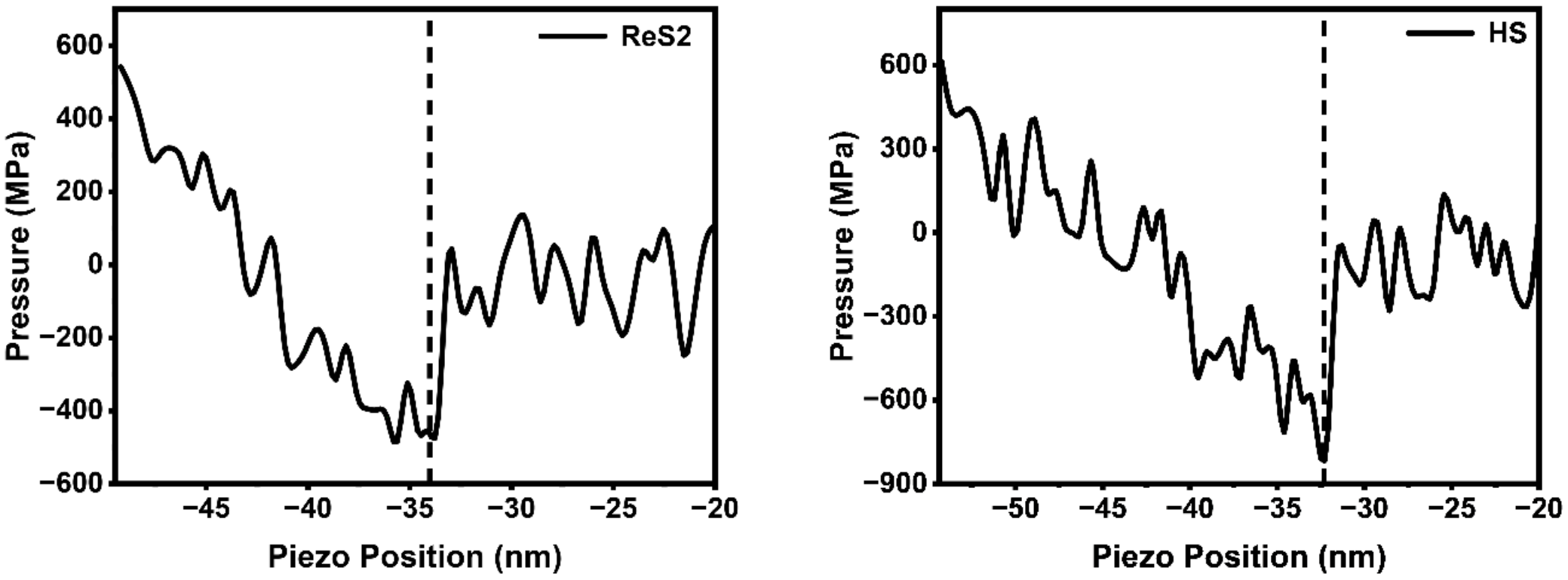

**Figure S6.** Tip pressure versus piezo position for the TERS approaches in Figure 6, with vdW contact positions indicated by dashed lines. Negative nominal pressure denotes attractive force; the positive values are effective force/area estimates.